\documentclass[letterpaper,twocolumn,10pt]{article}
\usepackage{usenix2019_v3}

\usepackage{tikz}
\usepackage{amsmath}
\usepackage{blindtext}
\usepackage{xcolor}
\usepackage{booktabs}
\usepackage{wasysym}
\usepackage{fancyvrb}
\usepackage{tikz}
\usepackage{amsmath}
\usepackage{amssymb}
\usepackage{fancyvrb}
\usepackage{array}
\usepackage{multirow}
\usepackage[table]{xcolor}
\usepackage{enumitem}
\usepackage[most]{tcolorbox}
\usepackage{fvextra}
\usepackage{pifont}
\usepackage{filecontents}
\usepackage{xspace}
\newif\ifcomments
\commentstrue
\ifcomments
    \newcommand{\ys}[1]{{\textcolor{red}{-#1-}}}
    \newcommand{\rr}[1]{{\textcolor{purple}{(radowan)-#1-}}}
    \newcommand{\wx}[1]{{\textcolor{orange}{(wx)-#1-}}}
    \newcommand{\yz}[1]{{\textcolor{teal}{(yz)-#1-}}}
\else
    \newcommand{\ys}[1]{}
    \newcommand{\rr}[1]{}
    \newcommand{\wx}[1]{}
    \newcommand{\yz}[1]{}
\fi

\newcommand{\mypara}[1]{\addvspace{1mm}\noindent{\bf #1}\hspace{1mm}}

\newcommand{\functionalmodel}
{executable model\xspace}

\newcommand{\svcb}{\texttt{SVCB}\xspace}
\newcommand{\https}{\texttt{HTTPS}\xspace}
\newcommand{\TargetName}
{\texttt{TargetName}\xspace}
\newcommand{\arec}{\texttt{A}\xspace}
\newcommand{\aaaa}{\texttt{AAAA}\xspace}

\newcommand{\cname}{\texttt{CNAME}\xspace}

\newcommand{\svcPriority}{\texttt{SvcPriority}\xspace}
\newcommand{\svcParams}{\texttt{SvcParams}\xspace}
\newcommand{\clienthello}{\texttt{ClientHello}\xspace}
\newcommand{\amode}{\texttt{AliasMode}\xspace}
\newcommand{\smode}{\texttt{ServiceMode}\xspace}

\newcommand{\alpn}{\texttt{alpn}\xspace}
\newcommand{\noalpn}{\texttt{no-default-alpn}\xspace}
\newcommand{\port}{\texttt{port}\xspace}
\newcommand{\ipfh}{\texttt{ipv4hint}\xspace}
\newcommand{\ipsh}{\texttt{ipv6hint}\xspace}
\newcommand{\ech}{\texttt{ech}\xspace}

\tcbset{
  takeawaybox/.style={
    colback=gray!10,      
    colframe=black,       
    boxrule=0.8pt,        
    before skip=6pt,
    after skip=6pt,
    boxsep=3pt,
    left=6pt,
    right=6pt,
    top=4pt,
    bottom=4pt,
  }
}
\tcbset{
  rfc/.style={
    colback=white,
    colframe=black,
    boxrule=0.5pt,
    arc=1pt,
    boxsep=3pt,
    left=3pt,
    right=3pt,
    top=2pt,
    bottom=2pt,
    fontupper=\ttfamily\small,
    before skip=6pt,
    after skip=6pt,
  }
}
\tcbset{
  dnsbox/.style={
    colback=white,
    colframe=black,
    boxrule=0.5pt,
    arc=1pt,
    boxsep=3pt,
    left=3pt,
    right=3pt,
    top=2pt,
    bottom=2pt,
    fontupper=\ttfamily\small,
    before skip=6pt,
    after skip=6pt,
  }
}

\newcolumntype{C}[1]{>{\centering\arraybackslash}p{#1}}

\newcommand{\yes}{\textcolor{green!60!black}{\ding{51}}} 
\newcommand{\rej}{\textcolor{red!75!black}{\ding{55}}}   
\newcommand{\nope}{\raisebox{0.0ex}{\Large$\circ$}}       
\newcommand{\partok}{\raisebox{0.2ex}{\small$\RIGHTcircle$}}

\newcommand{\dual}[2]{%
#1\,(mac) / #2\,(other)%
}

\begin{document}

\date{}

\title{\Large \bf DREAM: Model-Guided Testing of
Client-Side DNS Resource Record Handling}

\author{
{\rm Radowan Mahmud Redoy}\\
University of Virginia\\
Charlottesville, VA, USA\\
snf4za@virginia.edu
\and
{\rm Hyeonmin Lee}\\
Hanyang University\\
Ansan, South Korea\\
hyeonminlee@hanyang.ac.kr
\and
{\rm Yizhe Zhang}\\
University of Virginia\\
Charlottesville, VA, USA\\
yz6me@virginia.edu
\and
{\rm Wenxi Wang}\\
University of Virginia\\
Charlottesville, VA, USA\\
wenxiw@virginia.edu
\and
{\rm Yixin Sun}\\
University of Virginia\\
Charlottesville, VA, USA\\
ys3kz@virginia.edu
} 

\maketitle

\begin{abstract}

The Domain Name System (DNS) is rapidly evolving with new features such as \svcb/\https resource records, Encrypted Client Hello (ECH), and Happy Eyeballs v3.
These new features introduce complex behaviors for DNS clients (e.g., browser engines). 
Consequently, correct and reliable client-side handling of DNS responses has become increasingly critical in ensuring the functionality of the DNS protocol. 
However, such client-side behavior has not been systematically examined. 
To address this research gap, 
we develop DREAM (DNS Resource-record Evaluation through Automated Model-based testing), a model-guided testing framework based on RFC specifications to systematically discover and analyze DNS client behaviors across platforms. 
Unlike DNS server-side specifications which are generally deterministic and well-specified, client-side specifications involve many optional behaviors and even underspecified behaviors. 
DREAM tackles these challenges by enumerating underspecified cases and modeling using nondeterministic state transitions. 
Using DREAM, we generate 5.2K test cases 
and evaluate popular browsers
across five operating systems. We uncover 20 behavioral differences across clients: 4 RFC violations, 9 divergent implementation choices, and 7 unsupported features, leading to inconsistent connection results across clients and negatively affecting security, privacy, and user experience. 
Among them, we have submitted 10 bug reports involving implementation issues to browser engine vendors.

\end{abstract}

\section{Introduction}

Traditionally, the role of DNS clients such as browsers has been quite simple in interacting with the DNS ecosystem and establishing connections to the servers. For example, the browser sends DNS queries for \arec/\aaaa records, receives responses, and establishes connections to the IPs, following mechanisms defined in RFCs~\cite{rfc8305,rfc6724}.
However, recent developments in DNS---such as \svcb/\https records \cite{rfc9460}, Encrypted Client Hello \cite{rfc9849}, and Happy Eyeballs Version 3 \cite{ietf-happy-happyeyeballs-v3-02}--- 
introduce new functionalities and complex DNS client-side behaviors, where browsers now play a more active, decision-oriented role in handling DNS queries and responses. As tasks like endpoint selection, transport negotiation, and privacy mechanisms increasingly depend on these client-side decisions, clients have become an important component of the network stack whose behavior can directly affect connection and security outcomes.

While prior works have extensively studied DNS resolvers and
authoritative servers
~\cite{groot, scale, dnsmaude, resolverfuzz}, 
client-side DNS behavior has received
much less attention. 
Two recent studies performed black-box  testing for browsers regarding Happy Eyeballs (v1 and v2)~\cite{Sattler_2025} and DNS \https records~\cite{Dong_2024}. 
However, these studies relied on manually designed test cases and covered only selected behaviors. Manual testing becomes difficult as client behavior depends on combinations of records and parameters, optional RFC rules, and interactions across specifications. Consequently, we still lack a systematic understanding of how real-world DNS clients implement these features and whether identical DNS configurations lead to consistent connection decisions across implementations.

To fill this gap, we develop DREAM (DNS Resource-record Evaluation through Automated Model-based testing), a model-guided framework for systematically discovering and analyzing DNS client behavior. To the best of our knowledge, no formal model of DNS client-side behavior currently exists for these emerging features. 
We construct symbolic state-transition models of DNS client behaviors based on relevant RFCs, and then automatically extract execution paths and translate them into DNS configurations for black-box testing, enabling analysis on both open- and closed-source browsers.

\mypara{Challenges.} Unlike server-side specifications which are generally well-specified with mandated or recommended behaviors, client-side specifications introduce two key challenges: 
(1) Client-side specifications consist of many \emph{optional} behaviors, which will not result in RFC violations and yet may reveal critical implementation choices. Thus, unlike prior server-side studies that focused on checking RFC compliance~\cite{groot,scale, dnsmaude}, 
we aim to comprehensively analyze client implementations rather than restrict to non-compliance. 
Therefore, we model every possible non-mandatory behavior as an explicit nondeterministic state transition, where a state may move to any RFC-compliant successor rather than a single expected outcome; 
(2) Client-side specifications can be \emph{underspecified}, where there lacks description of possible behaviors, resulting in incomplete models if relying on the RFC text alone.
In order to identify and model such underspecified behaviors, we perform broader contextual investigation, cross-RFC analysis, and, at times, direct consultation with RFC authors and implementers to identify plausible implementation choices that are unspecified in RFCs. 
We then encode the identified underspecified behaviors similar to optional behaviors as nondeterministic state transitions. 
%
%
Finally, given the significantly larger number of states resulting from modeling optional/underspecified behaviors, 
we tackle the state-space explosion problem by bounding properties (e.g., number of records, chain length) and minimizing redundant cases while preserving execution path coverage. 


\mypara{Key findings.}
Our framework generates 5,258 test cases that are run against five popular browsers (Chrome, Firefox, Safari, Edge, and Brave) across five operating systems (Windows, macOS, Ubuntu, Android, iOS).
In total, we uncover 20 cases of behavioral issues or differences, including (1) \emph{RFC Non-compliance}: 4 RFC violations impacting multiple browser engines; 
(2) \emph{Divergent implementation choices}: 9 cases where browsers make different implementation choices for optional or underspecified behaviors.
While RFC-compliant, these choices can lead to different connection outcomes or security properties; 
(3) \emph{Unsupported features}: 7 cases where unsupported features or partial implementation lead to differences in DNS record handling, resulting in different connection endpoints and security properties across browsers. 
Additionally, our cross-platform analysis further reveals that these behavioral differences are primarily attributed to browser engines rather than stub resolvers in the operating system.

\mypara{Responsible disclosure.} 
We have submitted 10 bug reports of the most critical findings from the \emph{RFC Non-compliance} and \emph{Divergent implementation choices} categories to the browser vendors. Currently, 2 reports are confirmed, 2 reports are triaged, 4 reports are under active investigation, 1 is assigned and 1 report remain New.

\mypara{Summary.} 
We systematically study client-side DNS record handling and show that browser engines interpret identical DNS records differently, leading to divergent security/privacy properties and connection outcomes. These findings highlight the growing importance of systematically investigating the increasingly-complex client-side DNS behavior.
\section{Background and Motivation}
We first discuss background on the emerging DNS mechanisms that affect DNS clients. We then provide motivating examples of the importance of client-side handling and the challenges of modeling client-side behaviors. 

\subsection{New DNS Client-side Behaviors}
We consider several recent DNS-related RFCs and Internet drafts that introduce new behaviors to the client-side DNS resolution and subsequent connection process, namely, RFC 9460 \cite{rfc9460} for \svcb/\https, RFC 9848 \cite{rfc9848} and RFC 9849 \cite{rfc9849} for ECH, and Draft \cite{ietf-happy-happyeyeballs-v3-02} for Happy Eyeballs v3. 
We now briefly describe these new protocol standards. 

\noindent \textbf{\svcb/\https records} provide clients with  information needed to access a service~\cite{rfc9460}, such as supported protocols and port numbers.
The record has three key fields: \TargetName, \svcPriority, and \svcParams (i.e., a list of key-value pairs to provide information about the endpoint). 
In particular, the \ech  parameter provides cryptographic keying material to facilitate TLS Encrypted Client Hello~\cite{rfc9849}.

\noindent \textbf{\amode} in \https record supports aliasing at the zone apex level, where \cname is not permitted. Unlike \cname, it applies to a specific service and does not impact the entire domain, keeping the resolution process of other record types unaffected. 

\noindent \textbf{\smode} in \https record associates an alternative endpoint with the queried domain. Its \svcPriority must not be zero. Existing \svcParams 
include \alpn, \noalpn, \port, \ipfh, \ech, and \ipsh, while allowing extensibility through custom parameters. 

\noindent \textbf{Encrypted Client Hello (ECH)} allows a client to encrypt its initial \clienthello message in the TLS handshake, which would otherwise be sent in plain text, exposing information like SNI (Server Name Indication). 
Servers can advertise ECH configurations through the \texttt{ech} SvcParam.

\noindent \textbf{Happy Eyeballs v3 (HEv3)} defines example algorithms for reducing user-visible delays in dual-stack hosts, updating previous happy eyeballs versions \cite{rfc8305,rfc6555} that mainly focused on \arec and \aaaa records. 
Happy Eyeballs v3~\cite{ietf-happy-happyeyeballs-v3-02} incorporates \svcb/\https records into the DNS resolution process, 
by specifying instructions regarding new queries, DNS query order, resolution delays, sorting, and grouping mechanisms for alternative endpoints.


\subsection{Motivation and Related Work}
\label{background:fmt}

\mypara{Motivating example: optional behaviors.}
RFC-permitted client-side optional behaviors have led to different implementation choices and connection outcomes across browsers. For example, a Chromium bug report observes that Chrome does not utilize the advertised \texttt{h3} ALPN when \texttt{no-default-alpn} is present~\cite{chromium_no_default_alpn}. 
Consider the following DNS records:

\begin{tcolorbox}[dnsbox]
a    IN    AAAA    2600::2092

a    IN    HTTPS   1 . alpn="h3" no-default-alpn ech="v1"
\end{tcolorbox}

The bug report discusses several possible causes, but fails to identify the real root cause which is revealed by our framework: 
Chromium not only disregards the \texttt{h3} ALPN, but also rejects the entire \https RRset, following an optional behavior in RFC~9460 which allows clients to reject the entire SVCB RRset when all compatible records specify \texttt{no-default-alpn}, even when a connection could be established using an explicitly advertised non-default ALPN. 
In contrast, Firefox makes a different RFC-permitted implementation choice by retaining the \https record and utilizing the explicitly advertised \texttt{h3} ALPN.
Although both behaviors are permitted by RFC~9460, they result in substantially different connection outcomes, where 
Firefox establishes an H3 connection with \ech, whereas Chromium rejects the RRset and falls back to H2 without \ech, exposing the SNI. 

\mypara{Motivating example: underspecified behaviors.} 
Client-side behaviors can be underspecified, where the RFC does not have description on possible scenarios and leaves room for client-side interpretation. Such underspecified behaviors further exaggerate diverging implementation choices and connection outcomes. 
For example, RFC~9848 has a very short paragraph in Section 5.1 describing fallback in the presence of ECH. However, the description does not mention the possible scenario of an \emph{invalid} \ech configuration and how it should be handled by the client. Consider the following DNS records: 
\begin{tcolorbox}[dnsbox]
a    IN    AAAA    2600::2092

a    IN    HTTPS   1 . ech="invalid public name"
\end{tcolorbox}
Browsers exhibit diverging behaviors. 
Firefox falls back to using GREASE \ech, whereas Chromium-based browsers result in complete connection failure. 
Although both behaviors are RFC-compliant given that such scenario is unspecified, they result in drastically different connection outcomes. Thus, it is important to identify and expand such underspecification in order to comprehensively discover client behaviors. 

In both examples, identical DNS configuration results in different transport protocols, privacy properties and connection status across browsers due to optional and underspecified behaviors. Importantly, these examples show how the new client features can affect user experience, security and privacy, motivating a systematic approach to explore client behaviors.

\mypara{DNS client behavior studies.} 
Given the recency of new DNS features that affect clients, there exist very few studies on investigating client-side behaviors, all of which utilize small sets of empirically-designed test cases. 
Dong et al. \cite{Dong_2024} performed preliminary testing of browsers' support of DNS \https parameters using a small number of manually-crafted test cases. 
Sattler et al.~\cite{Sattler_2025} tested browsers' support for Happy Eyeballs v1~\cite{rfc6555} and v2~\cite{rfc8305}, which involve only \arec/\aaaa records, but did not consider Happy Eyeballs v3~\cite{ietf-happy-happyeyeballs-v3-02} and its interaction with \svcb/\https records. 
This research gap motivates us to leverage  formal model-based testing (FMT) to comprehensively investigate client-side behaviors. 


\mypara{FMT for DNS.}  Formal modeling abstracts a system into its relevant states and transitions, while FMT uses such models (e.g., state machines~\cite{jero2015leveraging,buzz}) to generate real-world test cases, making it well suited for black-box analysis of network protocol implementations for both open- and closed-source software. 
In the DNS space, all studies involving formal modeling focused on DNS server-side behaviors. 
GRoot~\cite{groot}, the first work to formalize DNS protocols, focused on verifying the correctness of zone files.
Liu et al.~\cite{dnsmaude} developed the first end-to-end formal semantics of DNS name resolution, focusing on server-side requirements (the study included clients only as query initiators and did not model any client-side behavior). 
SCALE~\cite{scale} used FMT to generate DNS zone files for testing the nameserver query lookup process using symbolic execution~\cite{symbolic_execution} techniques.
Furthermore, recent works have explored LLMs to develop automated platforms for model-based testing~\cite{mondal2026eywa,singha2026cornercase} 
across protocols;  
despite the use of LLM, these works still rely on user-specified components, data formats, or RFC-defined boundary constraints, with model quality ultimately verified through human review.
Since our goal is to produce a comprehensive DNS client model for behavioral testing rather than improving the general-purpose automated modeling platform, we prioritize ensuring the accuracy and comprehensiveness of the models and test cases. We therefore construct the DREAM models through expert analysis of the relevant RFCs~\cite{rfc9460, rfc9848, rfc9849} and Internet Drafts~\cite{ietf-happy-happyeyeballs-v3-02}, and use automation after model construction to systematically derive and execute tests.
To our knowledge, no prior work formally models these emerging client behaviors or applies FMT to systematically test them.

\mypara{Overview of our approach.} 
We leverage FMT to model DNS client-side behaviors and generate test cases for black-box testing to support both open- and closed-source browsers across platforms. 
As illustrated in the two motivating examples, DNS client-side specifications involve many optional and underspecified behaviors, which can lead to significantly different connection outcomes despite their RFC-compliance. 
To tackle underspecified behaviors, we identify and expand possible scenarios and action space that are not explicitly specified in the RFCs. Such expansion involves broader contextual investigation, cross-RFC analysis, and direct contact with RFC authors when needed (e.g., we reached out to the authors in the second motivating example to ensure our interpretation is correct).
Then, in order to capture the optional and expanded behaviors, we leverage nondeterministic transitions rather than assuming an expected behavior, contrary to prior work. 
Consequently, our approach creates
a large state space, and we tackle the state explosion challenge
through bounded exploration and test-case minimization. 
We describe the details of our framework in Section~\ref{sec:methodology}.



\begin{figure*}[t]
  \centering
  \includegraphics[width=\textwidth]{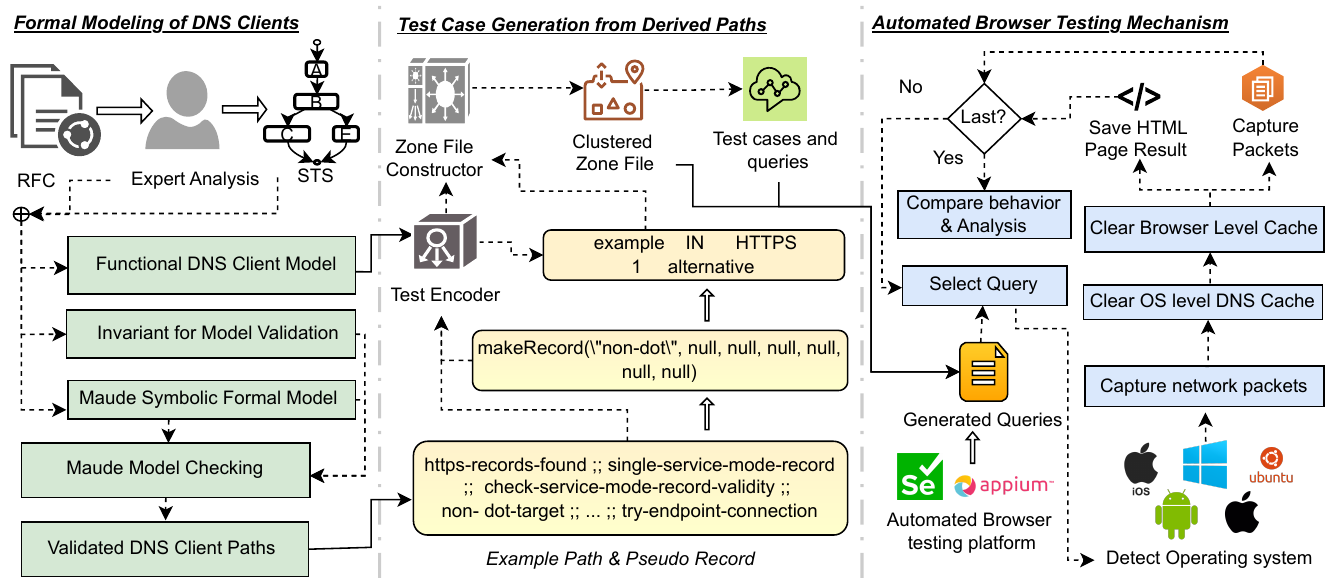}
  \caption{DREAM Framework Overview. The process consists of three distinct phases. (I) Formal modeling of DNS Clients, (II) Test Case Generation from execution paths, and (III) Automated browser testing mechanism.}
  \label{fig:core}
\end{figure*}


\section{Model-Guided Testing Framework}
\label{sec:methodology}

DREAM consists of three phases, illustrated in Figure~\ref{fig:core}: 
(i) Construct formal models for DNS client behaviors based on RFC specifications (Section~\ref{subsec:formal_model}); 
(ii) Perform exhaustive reachability analysis
to extract execution paths, which are encoded to zone files as test cases (Section~\ref{subsec:test_generation}); 
(iii) Integrate the generated zone files into the real-world automated browser testing setup. (Section~\ref{subsec:test_framework}).
Next, we discuss the details of each phase. 



\subsection{Formal Modeling of DNS Clients}
\label{subsec:formal_model}
\subsubsection{Overview}
The formal model is the technical core of our framework: it turns RFC specifications into an executable representation of DNS client decision logic. As shown in Figure~\ref{fig:core}, this phase starts from RFCs and Internet Drafts, uses expert analysis to extract client-side behaviors, encodes those behaviors as a state transition system and symbolic Maude model, validates the model with DNS-specific invariants,
and outputs DNS client paths for test-case generation.

Our approach covers the specifications that jointly define modern browser-side DNS behavior: RFC 9460~\cite{rfc9460} for the \svcb/\https records, RFC 9848~\cite{rfc9848} and RFC 9849~\cite{rfc9849} for ECH, and the Happy Eyeballs v3 draft~\cite{ietf-happy-happyeyeballs-v3-02}. These documents interact in practice. 
Therefore, analyzing them together is essential for exposing cross-RFC behaviors that would be missed by treating each specification in isolation.


The model is designed to capture the full behavior space a browser may enter, rather than a single expected execution. RFC keywords~\cite{rfc2119} guide the encoding: "MUST" rules become required transitions, while "SHOULD" and "MAY" rules become modeled alternatives, each added as its own branch, so no permitted choice is collapsed into a single assumed path.

Underspecified behaviors are handled differently. Since the RFC gives no expected outcome, we identify plausible outcomes by examining related specifications and surrounding context, cross-RFC analysis and, when necessary, consulting RFC authors or implementers. Unlike optional behaviors, which have an explicit, bounded set of RFC-permitted choices, underspecified cases may admit one or more plausible outcomes that we must derive. We encode these outcomes as additional model transitions, such as when a particular record type is absent from a DNS response.

DREAM's execution-path-based test generation exercises both kinds of alternatives systematically. This lets the model expose both RFC violations and implementation choices that result in divergent browser behaviors.
Below, we first describe the state-transition abstraction and then explain how we encode, explore, and validate it.
 
\subsubsection{State-Transition Abstraction of Client Behavior}
We abstract DNS client behavior as a state transition system. Each state represents a client-side processing context, such as receiving an \https RRset, validating parameters, or falling back to non-SVCB connection. Each transition represents an RFC-defined or permitted decision that moves the client to the next context. We use a state transition system rather than a fixed finite-state abstraction because DNS client behavior can be naturally unbounded: for example, an \amode record can point to another name that again returns \amode records, creating an alias chain whose length depends on the input configuration and client-imposed chain limit.

\begin{figure}[h]
  \centering
  \includegraphics[width=\columnwidth]{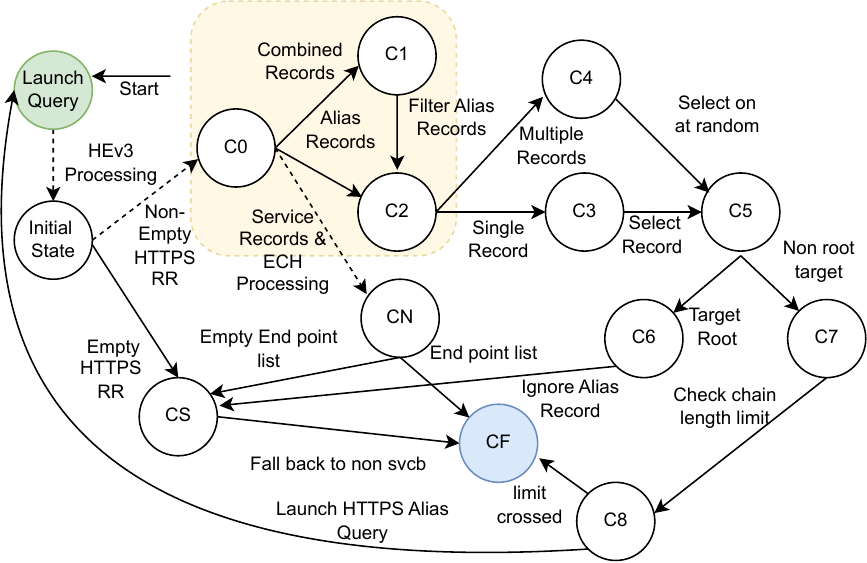}
  \caption{State transition system for HTTPS \amode processing (RFC 9460 \cite{rfc9460}). Green circle = initial state; blue circle = final state. Dotted lines = internal processing.
  }
  \label{fig:fsm}
\end{figure}

\mypara{AliasMode example.} Figure~\ref{fig:fsm} illustrates this abstraction using \https \amode processing from RFC 9460. Starting from an \https response, the model first distinguishes between an empty RRset, an \amode RRset, and a mixed \amode/\smode RRset; an empty RRset leads to non-SVCB fallback, while a mixed RRset triggers the RFC rule that \amode behavior takes priority over \smode records. Within \amode processing, the model captures whether there is a single alias or multiple aliases (where selection may be randomized), whether the \TargetName is root or non-root, and whether the alias chain exceeds the client-imposed limit. A root target leads to fallback, while a non-root target launches another round of DNS queries and loops back to the response-processing state with an updated chain depth.

This example demonstrates our central modeling principle: each RFC-relevant decision becomes an explicit transition, including optional and underspecified behaviors. The resulting paths can then be systematically explored instead of selected manually.

\mypara{Model scope.}
Although Figure~\ref{fig:fsm} focuses on \amode, 
our model covers full client-side behavior space. For \https \smode, we model record selection, priority and target handling, parameter validation, invalid RRsets, and connection states. 
For ECH, we model configuration properties 
together with the client decisions that determine whether ECH is used, retried, or rejected. For Happy Eyeballs v3, we model query-launch behavior and query response types, including cases where expected records are missing or delayed. Together, these components model how emerging DNS features affect browser resolution and connection establishment.
\subsubsection{Encoding and Validating the Model in Maude}
After defining the state transition system, 
we encode it as a symbolic rewriting-logic model in Maude~\cite{maude}, a rewriting logic based formal specification language which has been widely used~\cite{dnsmaude,weghorn2022n,urquiza2019resource}, whose symbolic reachability analysis enables systematic exploration of nondeterministic and optional behaviors. 
In our encoding, each state captures the current client-processing context, and each rewrite rule encodes one plausible transition that the client may take.

Formally, we represent a DNS client state as a tuple $s = \langle CI, CM, CD, PL \rangle$, where $CI$ denotes the client input/query context, $CM$ denotes the client mode, $CD$ records the current chain depth, and $PL$ is a path log that records the sequence of decisions made. 
An execution of the symbolic model is:
\[
s_0 \xrightarrow{a_1} s_1 \xrightarrow{a_2} \cdots \xrightarrow{a_n} s_n
\]
where each $s_i$ is a client state and each $a_i$ is a labeled transition, such as \textit{service-mode-found}, \textit{sort-by-priority}, or \textit{fallback-to-non-svcb}. The corresponding path log is $\pi = a_1 ;; a_2 ;; \cdots ;; a_n$. This explicit path log is crucial: it is the bridge between the formal model and the next phase of the framework, where paths are encoded into concrete DNS zone entries.

        

\begin{figure}[h]
  \centering
  \footnotesize
\begin{Verbatim}[
  frame=single,
  framesep=6pt,
  numbers=left,
  numbersep=6pt,
  commandchars=\\\{\}
]
  rl [alias-records-found] :
    abstract-resolving(\textcolor{blue}{process-https-rrset}
        (CI:ClientInput, CM:ClientMode, 
        CD:ChainDepth, PL:PathLog))
    \textbf{=>} abstract-resolving(\textcolor{blue}{process-alias-records}
        (CI, CM, CD, PL)) .
  rl [https-combined-records-found]:
    abstract-resolving(\textcolor{blue}{process-https-rrset}
        (CI:ClientInput, CM:ClientMode, 
        CD:ChainDepth, PL:PathLog))
    \textbf{=>} abstract-resolving(\textcolor{blue}{process-combined-records}
        (CI, CM, CD, PL)) .
\end{Verbatim}
  \caption{DNS \https record processing based on record type, encoded in Maude rewrite logic, providing coverage for \amode, and a combined set of records. State names are highlighted in blue.}
  \label{fig:https-record-processing}
\end{figure}

Figure~\ref{fig:https-record-processing} shows a representative Maude encoding of the section highlighted in yellow in Figure~\ref{fig:fsm}. The non-empty \https RRset-processing state C0 in Figure~\ref{fig:fsm} is represented by \texttt{process-https-rrset} in lines 2 and 8. At this state, a client may receive \amode records, \smode records, or a combination of both. 
We encode these alternative possibilities as separate rewrite rules from the same symbolic state \texttt{process-https-rrset}. 
In Figure \ref{fig:fsm} from C0  we can transit to C1 or C2, and in Maude we represent them as \texttt{process-alias-records}, \texttt{process-combined-records} which themselves expand into separate branches as per specified RFC behaviors. 
This encoding keeps RFC nondeterminism and implementation-permitted choices explicit in the model, preserving alternative client decisions as reachable branches rather than reducing them to manually selected examples. 

\mypara{Bounded path exploration.}
A key challenge of FMT is state-space explosion from optional choices, parameter combinations, and edge cases.
We address this challenge during Maude reachability analysis by parameterizing factors such as
the number of records and alias-chain depth. Maude's search command then enumerates paths that reach final client states within these bounds. During exploration, the model starts with an empty path log and appends transition labels and parameter properties as rules fire, producing the validated DNS client paths shown at the end of the formal-modeling phase in Figure~\ref{fig:core}. These bounds make the search finite while preserving the behaviors needed for systematic test generation.

\mypara{Model validation.}
Before using the generated paths, we validate both the internal consistency of the symbolic model and its correspondence to RFC requirements.
To validate consistency, we encode the DNS-specific invariants over reachable states and path logs.
These invariants validate alias-chain bounds, ServiceMode priority ordering, rejection of misordered or duplicate parameters, and whether fallback to non-SVCB resolution occurs only from permitted states. Next, we use the Maude model-checker~\cite{eker2003maude,10.1007/s00165-019-00486-z} to verify these invariants over all generated paths
following established model-checking practice~\cite{su2026cillctiguidedinvariantgeneration, dnsmaude, ouyang2024multigrainedspecificationsdistributedmodel}. 
We validate RFC correspondence by manually mapping each extracted rule to its corresponding states and transitions. Similar manual validation practice has been used in prior model-based testing work to assess model quality \cite{mondal2026eywa}. Vendor acknowledgment of our findings (Table~\ref{tab:reported_issues}) and code corroboration against Chromium and Firefox codebases further confirm our validation.

\subsection{Test Case Generation}
\label{subsec:test_generation}

The goal of the test-generation phase is to convert validated execution paths from the formal model into concrete DNS inputs while preserving the client decisions encoded in each path. The key technical challenge is path-preserving concretization: each generated test case must be a real DNS configuration served by our authoritative nameserver, yet still correspond to the modeled behavior it was derived from.

As shown in the middle of Figure~\ref{fig:core}, 
the path matcher and test encoder convert each execution path into concrete DNS zone entries — instantiating \svcParams, \TargetName, \svcPriority and ECH configurations with testbed values, reconstructing \amode chains and mutating ECH configuration fields as specified by the path.
%
%
Each test case defines a DNS configuration for a unique subdomain. We group these cases into zone files, with each subdomain mapped to a reference web connection in our testbed. This allows the automated testing phase to issue one concrete query per test case and observe which connection parameters (e.g., endpoint, ech)
that the browser actually used. This path-to-record conversion can produce many redundant parameter combinations. We therefore need to minimize the test suite while preserving behavior coverage, and then validate the generated cases.

\mypara{Test case minimization.} The formal model can 
enumerate all inter-record parameter combinations, but testing them all is impractical: even two records produce 528K cases. So, we  reduce combinations that exercise the same client behavior while preserving distinct selection, validation, fallback, and connection behaviors.


For example, for multiple \smode records, the key question is which record the client selects after applying priority and compatibility rules. Once selected, the remaining valid records should not change that record's parameter-processing behavior. We therefore exhaustively vary the \svcParams of the to-be-selected record and instantiate the remaining records with fixed valid templates, 
to preserve multi-record selection coverage without redundant cross-products. 



We similarly reduce other sources of growth, such as bounding \amode alias chains to two iterations, testing \ech configuration variations separately before combining valid ECH with other \svcParams, and replicating HEv3 tests without authoritative \arec/\aaaa records to test negative-answer behavior. Together, these reductions keep the test suite tractable while retaining behaviors that can change a browser's DNS resolution or connection outcome.

\mypara{Generated test suite.}
After minimization, the model yields approximately 1.9K execution paths across \amode (26), combined \amode/\smode (26), invalid-record (402), single-\smode (452), multiple-\smode (904), and ech (128) scenarios.
The 52 \amode and combined-record paths produce 208 tests by varying owner-side \arec/\aaaa records, with additional \svcParams variation for the combined cases. The 402 invalid-record paths map directly to 402 tests. The 1,356 \smode paths include 452 single- and 904 multiple-record paths, which we test with and without ECH. We further vary target names and place ECH with either IP hints or associated \arec/\aaaa records to test ECH compliance, retry behavior, and interactions with other \svcParams. 
In total, 5,258 concrete test cases are produced.


\mypara{Test case validation with \functionalmodel.} 
Before testing browsers, we verify that each generated test case follows its corresponding symbolic path. We build a Maude \functionalmodel, following prior work on executable protocol models~\cite{bhargavan2017verified}, that operates on concrete DNS record values rather than symbolic choices.
Whereas the symbolic model uses rewrite rules to enumerate possible transitions, the \functionalmodel uses auxiliary functions and equations to process one concrete record set at a time. We convert each generated DNS test case into an abstract Maude record structure while preserving values and parameter order, run the \functionalmodel, and compare the triggered path log with the original symbolic path log. A match indicates that the generated zone entry should drive a compliant client through the intended path. Appendix~\ref{appendix:executable_model} provides further details.

\subsection{Automated Browser Testing}
\label{subsec:test_framework}

With the generated DNS queries and corresponding zone records in Section~\ref{subsec:test_generation}, we build an automated framework to conduct experiments in real-world environments. We use Selenium \cite{gundecha2012selenium} to develop an automated testing pipeline to execute test queries across desktop platforms, including Windows, Ubuntu, and macOS. For mobile platforms, we use Appium \cite{appiumbook} to replicate the same framework.

\mypara{Minimize caching effect.} 
To minimize interference due to caching and accurately evaluate client-specific behavior, we set the TTL for all zone entries to zero and each query 
has a unique subdomain to isolate its behavior. We evaluate each query three times. Between each run, the framework clears the OS-level 
and browser-level DNS caches along with browsing history to ensure each test operates on fresh DNS responses, which we further validate through captured PCAPs. 

\mypara{Packet capture.} We employ packet capture tools to obtain a detailed view of client-side behavior during resolution and connection establishment.
For Android, we use the open-source PCAPdroid~\cite{pcapdroid} to capture DNS query PCAPs, which has previously been used in mobile network-based studies for packet capture~\cite{campo2024inferring}. It works via a local VPN-based proxy on the local machine, and we configured it to connect to our own resolver. 
For iOS, we use Apple's Remote Virtual Interface (RVI) to capture network traffic from the physical iPhone through Wireshark on a connected Mac~\cite{apple_packet_trace}.
Additionally, we introduce pre-calculated delays in DNS responses via a \texttt{dnsdist} proxy to evaluate timing-dependent features of Happy Eyeballs v3 (HEv3).
After each test run, we analyze captured traffic to examine query ordering, resolution delays, and the final TLS connection SNI, enabling us to further analyze client behaviors.



\section{Experimental Setup}
Our controlled real-world test environment comprises of seven servers, representing different stakeholders. We deploy a custom \texttt{BIND9} recursive resolver and authoritative name server to support specific test cases involving client failures.
To represent multiple \https records, we deploy two sets of servers. Each set includes two servers with different IPs (correspond to the \ipfh/\ipsh parameters) and  
one server with IP from \arec/\aaaa records for the target name. 
We intentionally assign different IPs since previous study~\cite{Dong_2024} has observed different IPs between \ipfh/\ipsh parameters and \arec/\aaaa records in real-world configurations. 
Each server 
operates on both default (443) and custom (44301) ports. 

\begin{figure}[t]
  \centering
  \includegraphics[width=\columnwidth]{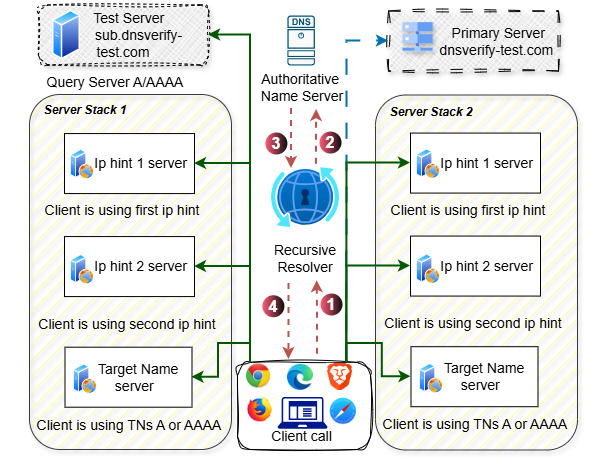}
  \caption{Overview of our experimental setup.}
  \label{fig:experimental-setup}
\end{figure}

Figure \ref{fig:experimental-setup} illustrates the resolution and connection flow: clients query the resolver, which queries the authoritative server and returns the result (red lines).
Clients may receive \arec, \aaaa, and \https records for the queried domain and either follow the target name or directly utilize \arec/\aaaa records for connection establishment (green lines). Clients that do not support \https records fall back to \arec or \aaaa records, while supporting clients may utilize available \svcParams.

Each server hosts an HTML page containing metadata about the connection, including the observed IP, port, ALPN, and ECH values. This allows us to identify connections and extract the utilized features by inspecting the returned responses. We use NGINX with OpenSSL 
to support ECH~\cite{arutyunyan2026ech, openssl2026ech}. Browsers may not honor target names or use IP hints and port, making it hard to detect features such as sorting or random selection. To address this, we leverage ECH configurations. For experiments involving randomization and selective features  for \https \smode records, we deploy multiple valid ECH configurations for the \arec and \aaaa servers, where each ECH config in each \https record corresponds to a unique base64 value. These configurations differ only in their public name, enabling us to verify usage by observing the public name in connections. 

\section{Results}
We use the 5,258 generated test cases to evaluate five main browsers (Chrome, Firefox, Safari, Edge, Brave) on five operating systems (Windows, macOS, Ubuntu, Android, iOS) and identify 20 diverging behaviors with respect to \https / \svcb, ECH, and HEv3 handling: 4 RFC violations (RV), 9 implementation choices (IC), and 7 unsupported features (UF), summarized in Table~\ref{tab:behavior-differences}. We define the categories as: (1) \emph{RFC violation (RV)}: A RFC MUST requirement not followed or violated; (2) \emph{Implementation Choice (IC)}: the behavior does not violate any MUST requirement, but diverges due to different implementation choices (e.g., as a result of optional MAY behaviors or underspecified behaviors) and the divergence can result in significant difference in connection outcomes; 
(3) \emph{Unsupported Feature (UF)}: RFC-specified functionalities not yet implemented, affecting the connection outcomes. 
Overall, these divergences result in different connection outcomes beyond the DNS resolution (e.g., connection endpoints, connection success, protocol negotiation, encryption) for the same DNS and server configurations, which can negatively affect users. 
Full results can be found in Appendix~\ref{appendix:behavior_list}.

\begin{table*}[!t]
\centering
\small
\setlength{\tabcolsep}{4pt}
\renewcommand{\arraystretch}{1.15}

\begin{tabular}{
    p{0.10\textwidth}
    p{0.50\textwidth}
    c
    c
    c
    p{0.07\textwidth}
}
\toprule
\textbf{Stage} &
\textbf{Observed Difference} &
\textbf{Chromium} &
\textbf{Firefox} &
\textbf{WebKit} &
\textbf{Category} \\
\midrule

\textbf{AliasMode}
& WebKit follows the \amode target.
& \nope & \nope & \yes
& UF \\

\midrule

\multirow{2}{*}{\textbf{Combined}}
& WebKit utilizes \smode while \amode records are present.
& \yes & \yes & \rej
& RV \\
\cmidrule(lr){2-6}

& Chromium differs in handling \amode records with root-target.
& \partok & \yes & \yes
& IC \\

\midrule

\multirow{6}{*}{\textbf{ServiceMode}}
& WebKit follows the \smode target.
& \nope & \nope & \yes
& UF \\
\cmidrule(lr){2-6}

& WebKit uses \smode-target IP addresses.
& \nope & \nope & \yes
& UF \\
\cmidrule(lr){2-6}

& WebKit utilizes \ipfh and \ipsh.
& \partok & \nope & \yes
& UF\\
\cmidrule(lr){2-6}

& Clients differ significantly in managing large packets.
& \partok & \yes & \yes
& IC\\
\cmidrule(lr){2-6}

& Chromium does not follow the specified port, but rejects the record
& \partok & \yes & \yes
& UF \\
\cmidrule(lr){2-6}
& Chromium conditionally handles \texttt{no-default-alpn}.
& \partok & \yes & \yes
& IC \\
\midrule




\multirow{2}{*}{\textbf{Multiple RRs}}
& Firefox does not randomize same-priority \smode records.
& \yes & \rej & \yes
& IC \\
\cmidrule(lr){2-6}

& Firefox prioritizes \ech over \svcPriority.
& \yes & \partok & \yes
& IC \\

\midrule

\multirow{3}{*}{\textbf{Invalid RRs}}
& WebKit utilizes malformed \https records. (Duplicate/misorder)
& \yes & \yes & \rej
& RV \\
\cmidrule(lr){2-6}

& Firefox, WebKit use self-inconsistent record with \noalpn.
& \yes & \rej & \rej
& RV \\

\cmidrule(lr){2-6}
& None of the engines maintain mandatory-key based self-consistency
& \rej & \rej & \rej
& RV \\

\midrule

\multirow{2}{*}{\textbf{ECH}}
& ECH support differs significantly across implementations.
& \partok & \yes & \nope
& UF \\
\cmidrule(lr){2-6}

& Chromium results in hard failure with an invalid public name.
& \partok & \yes & \nope
& IC \\

\midrule

\multirow{4}{*}{\textbf{HEv3}}
& Firefox requires DoH on macOS.
& \yes & \partok & \yes
& IC \\
\cmidrule(lr){2-6}

& WebKit utilizes \https records in case of negative \arec/\aaaa answers.
& \nope & \nope & \yes
& UF \\
\cmidrule(lr){2-6}

& Firefox does not follow the HEv3 DNS query order.
& \yes & \rej & \yes
& IC \\
\cmidrule(lr){2-6}

& Chromium and Firefox do not follow resolution delay.
& \nope & \nope & \partok
& IC \\


\bottomrule
\end{tabular}

\caption{
Major behavioral differences observed in HTTPS/SVCB processing.
\protect\yes~= supported,
\protect\partok~= partial/conditional,
\protect\rej~= RFC guideline not maintained,
and \protect\nope~= unsupported/not implemented.
Category: \textbf{UF} = unsupported feature,
\textbf{IC} = implementation choice, and
\textbf{RV} = RFC violation.
}
\label{tab:behavior-differences}
\end{table*}


\mypara{Responsible party: browser engines.} Our observed behaviors primarily follow browser engines rather than operating systems: Chromium-based browsers (Chrome, Edge, Brave) and Firefox are each consistent across Windows, Ubuntu, macOS, and Android, 
while all of the browsers on iOS exhibit the same behaviors due to the use of WebKit, 
which is consistent with Apple's App Store Review Guidelines~\cite{apple_app_review_guidelines}. 
We therefore organize our findings by browser engines across different OSes. In Table~\ref{tab:behavior-differences}, \textit{Chromium} denotes Chrome, Brave, and Edge on Windows, Ubuntu, macOS, and Android; \textit{Firefox} denotes Firefox on these same OSes; and \textit{WebKit} denotes Safari on macOS/iOS plus Chrome, Brave, Edge, and Firefox on iOS. 

\mypara{Responsible disclosure.} We have submitted 10 new bug reports based on our findings, summarized in Table~\ref{tab:reported_issues}.
We focus on submitting bug reports for behaviors where there exist significant and negative consequences due to non-compliance or compliant-but-undesirable implementations.

Next, we describe the diverging behaviors in detail with correctly-configured DNS RRs in Section~\ref{subsec:valid_analysis}, and with incorrectly-configured DNS RRs in Section~\ref{subsec:invalid_analysis}.

\begin{table*}[t]
\centering
\small
\renewcommand{\arraystretch}{1.18}

\begin{tabular}{p{0.12\textwidth} p{0.66\textwidth} p{0.15\textwidth}}
\toprule
\textbf{Implementation} & \textbf{Issue} & \textbf{Status} \\
\midrule

\multirow{3}{*}{Chromium}
& DNS truncation and TCP retry can cause the HTTPS query to be canceled.
& Confirmed \\
\cmidrule(lr){2-3}
& Invalid ECH configuration causes a hard connection failure instead of fallback.
& New \\
\cmidrule(lr){2-3}
& Chromium does not reject self-inconsistent HTTPS records with missing mandatory keys.
& Assigned \\

\midrule

\multirow{3}{*}{Firefox}
& Self-inconsistent HTTPS records with \noalpn are utilized.
& Confirmed \\
\cmidrule(lr){2-3}
& Same-priority HTTPS/SVCB records are not randomly shuffled.
& Open (Triaged) \\
\cmidrule(lr){2-3}
& Firefox does not reject self-inconsistent HTTPS records with missing mandatory keys.
& Open (Triaged) \\
\midrule

\multirow{4}{*}{WebKit}
& Self-inconsistent HTTPS records with \noalpn are utilized.
& Under Investigation \\
\cmidrule(lr){2-3}
& HTTPS/SVCB RRsets with duplicate or incorrectly ordered SvcParamKeys are not rejected.
& Under Investigation \\
\cmidrule(lr){2-3}

& ServiceMode records are utilized when a valid AliasMode record is present.
& Under Investigation \\
\cmidrule(lr){2-3}
& WebKit-based browsers do not reject inconsistent \https records with missing mandatory keys.
& Under Investigation \\
\bottomrule
\end{tabular}

\caption{List of issues disclosed to browser engines and their 
current reported status.}
\label{tab:reported_issues}
\end{table*}

\subsection{Behavioral Analysis for Valid RRs} 
\label{subsec:valid_analysis}
\mypara{\amode \https Records} enable aliasing at the zone apex. A client may receive an \amode record which redirects it to another \TargetName forming an alias chain which is subject to a chain-length limit implementation.



\noindent \emph{Unimplemented Feature.} Chromium-based browsers and Firefox do not follow \amode records due to lack of implementation and use \arec/\aaaa records of the original query to establish the connection (UF). On the contrary, WebKit-based browsers follow \amode, and launch  \https, \aaaa, and \arec queries for the retrieved \TargetName and follow the responses to establish a connection. 
This finding is consistent with prior work~\cite{Dong_2024}. 

\noindent \emph{Unspecified behaviors.} RFCs do not specify whether the queries should be issued sequentially or in parallel when following \TargetName, and also do not suggest any appropriate chain length limits beyond the minimum of 1 (i.e., follow  \TargetName for only one iteration). 
We discover that WebKit issues queries in parallel 
for all available alias targets, rather than limiting resolution to a single randomly-selected target at a time. 
Furthermore, our multi-level chaining tests reveal that WebKit  implements a chain length limit of 1, which is the minimum value. If a domain configures multi-level aliasing (i.e., chain length $>1$), WebKit clients will result in a hard failure if no other DNS record is available.

\noindent \emph{Coexistence of \amode and \smode records.}
RFC~9460 requires clients to ignore \smode records when a valid non-root \amode is present, but a root-target (`.') \amode record MAY be ignored.
We observe two categories of behaviors in handling the co-existence scenarios. 
First, Webkit exhibits RFC non-compliance by always using \smode even when a valid non-root \amode is present. 
Second, Chromium and Firefox exhibit diverging implementation choices in the co-existence of \amode and \smode records, where  Firefox correctly uses \smode records when there is a root-target \amode record, while Chromium ignores \smode as long as there is \amode present and falls back to a non-SVCB connection, 
failing to utilize \svcParams (e.g., \texttt{alpn}, \texttt{ech}) and resulting in a difference in the 
connection status across browsers. 
Furthermore, Chrome's behavior of ignoring \smode has security implications, 
where a hostile DNS intermediary may forge a root-target \amode record to block services, protocols, or ports, and thus RFC~9460 recommends ignoring root-target \amode records~\cite{rfc9460} (although not mandating it). 

\noindent \textit{Vendor Disclosure:} We have reported to Apple that WebKit uses coexisting \smode records even when a valid non-root \amode record is present, violating RFC 9460's MUST requirement (RV). The report has been acknowledged and is currently under investigation.





\mypara{\smode \https Records}
%
represent alternative endpoints and associated \svcParams. We analyze client processing of \smode records and identify differences in terms of both unsupported features and implementation choices.


\noindent \textit{Unsupported features for \TargetName.} 
For a non-root \texttt{TargetName}, clients should launch additional queries to resolve the alternative endpoint. WebKit is the only tested implementation that follows \smode targets, issuing \https, \aaaa, and \arec queries with a chain-length limit of 1. Chromium-based browsers and Firefox do not follow the non-root \TargetName (UF) and instead establish connections using \arec/\aaaa records of the original domain.

\noindent \textit{Unsupported features for \port.} Port indicates service to an alternative endpoint, which clients are expected to utilize to establish a connection. 
Firefox and WebKit both support and utilize the \port parameter. 
However, Chromium has not implemented support for \port. 
Port is a \emph{mandatory} key, and clients MUST implement mandatory keys or ignore any records that include them~\cite{rfc9460}. Compliant with this rule, Chromium-based browsers discard any \smode records that have the \port parameter. However, this behavior may not be apparent to users or operators, as the same configuration with \port remains usable in Firefox and WebKit. This difference can therefore result in unexpected connection outcomes across browsers despite being RFC-compliant, which negatively affect user experience~\cite{google_port_issue, google_https_port_issue}. 
Moreover, to understand whether the \port parameter is used in DNS HTTPS RRs, we perform an analysis using a public DNS HTTPS dataset for Tranco top million domains~\cite{keyinfra_datasets}, where we identify
30 apex and 18 www \https records containing \port, showing that this difference can have real-world impact.
\noindent \emph{Diverging implementations for \noalpn.}
RFC~9460 mentions that clients MAY discard the entire RRset when all RRs indicate \noalpn, even if the specified \alpn is supported and the connection could have succeeded.
Chromium follows this optional behavior, discarding the HTTPS RRset and its associated \svcParams, whereas Firefox and WebKit retain the record and utilize the explicitly advertised \texttt{h3}. We describe this motivating example in Section~\ref{background:fmt}, which results in undesirable differences in connection outcomes. This issue is also observed by other Chromium users~\cite{chromium_no_default_alpn}, and our analysis helps identify the root cause. 
\noindent \textit{Diverging implementations for IP hints.} \ipfh and \ipsh parameters provide IP addresses to reach the target endpoint.
We find an unexpected behavior in Chromium when processing large \https responses in the presence of multiple IP hints. 
When there are multiple \smode records with multiple \ipfh and \ipsh along with other \svcParams, including valid \ech, 
clients should process the advertised \svcParams normally. 
However, Chromium fails to utilize valid \ech parameters in Windows and macOS when the response size becomes large. 
We observe the behavior irrespective of \svcPriority. Such behavior is not specified in any RFC, indicating issues in Chromium's implementation. 


\noindent \textit{Vendor Disclosure:} We reported the above issue to Chromium. It occurs when the increased response size triggers DNS truncation (TC), causing Chromium to retry the HTTPS query over TCP. However, \arec/\aaaa responses arrive before the TCP retry completes, allowing connection establishment to proceed and causing Chromium to cancel the pending HTTPS lookup. Consequently, the HTTPS response is not utilized, including its valid \texttt{ech} parameter. The Chromium issue is currently focused on collecting data to characterize these \https RR lookup failures and improve lookup success rates.

\mypara{Multiple Record Management:}
There can be more than one \smode record with the same or differing priorities. 
Browsers are largely consistent in handling multiple records and parameters, including grouping based on security protocols, \svcPriority-based sorting, or random selection. The only exception is Firefox, which fails to perform random shuffle when multiple records have the same priority (IC). RFC~9460 recommends shuffling the order of same-priority records to provide uniform load balancing. Another notable difference is that Firefox prioritizes \ech advertising records once grouping based on \alpn is done. This is an optional behavior portraying an implementation choice for Firefox, however, in terms of privacy, this can create a difference between Chromium and Firefox. 



\noindent \textit{Vendor Disclosure:} We reported to Mozilla that Firefox does not randomly shuffle same-priority \smode records, whereas other browsers exhibit randomized selection. Mozilla has triaged our report as a Networking: DNS defect (P3/S4) and tracks it as part of its HEv3 implementation.



\mypara{ECH Configurations:}
The \ech parameter indicates that a server supports ECH. It carries a base64-encoded string containing server configurations used to construct the encrypted \clienthello. 
Chromium-based browsers and Firefox support \ech and use it when a valid configuration is available. When no suitable configuration is available, both use GREASE \ech. If the server returns supported \texttt{retry\_configs} due to a key mismatch, both retry using the new configuration, consistent with prior work~\cite{Dong_2024}. WebKit-based browsers do not support \ech\footnote{Apple provides an experimental implementation of ech, not integrated in any real product.}. 
Chromium and Firefox require a supported ech version, KEM ID, and cipher suite, falling back to GREASE otherwise. Invalid public keys cause a hard failure in all supported browsers. Appendix Table~\ref{tab:results-summary-ech} summarizes browser behavior across varying \ech configurations.

We uncover a difference in handling invalid \texttt{public\_name} between Chromium-based browsers and Firefox. When the public name is valid and all version conditions are satisfied, both use the configuration. However, when \texttt{public\_name} is structurally invalid while the configuration advertises a supported ECH version, Firefox uses GREASE ECH, whereas Chromium-based browsers hard fail with \texttt{ERR\_INVALID\_ECH\_CONFIG\_LIST} (IC). Consequently, the same ECH configuration results in different connection outcomes: Firefox proceeds using GREASE, while Chromium-based browsers fail the connection.

A previously submitted Chromium issue\footnote{\url{https://issuetracker.google.com/issues/485920228}} similarly documented failure to fall back to a non-SVCB connection when ECH fails with an \texttt{SSL\_PROTOCOL\_ERROR}. The discussion attributes this behavior to RFC 9848 Section~5.1, which requires ECH-capable SVCB-optional clients to switch to SVCB-reliant connection establishment when SVCB resolution succeeds and all alternative endpoints advertise \ech. 
However, this section does not explicitly address invalid \ech configurations, which cause a similar failure in our tests.
In our discussion with the RFC authors, they clarified that the anti-fallback rule is intended to protect against active attacks by untrusted network intermediaries. In our tests, Firefox proceeds using GREASE, whereas Chromium fails the connection resulting in different connection outcomes across browsers.

\noindent \emph{Cross analysis:}
We perform additional analysis involving the interplay between ECH and other components in the process. 
We observe proper and consistent construction of the \clienthello utilizing ECH among supported browsers. Additionally, none of the browsers 
wait for \svcb resolution to complete before sending the initial \clienthello. 

\noindent \emph{Vendor Disclosure:}
We reported to Chromium that a structurally invalid \texttt{public\_name} can cause a hard connection failure whereas Firefox falls back using GREASE ECH. The status of this report remains as New.

\mypara{HEv3:} For Happy eyeballs version 3 we primarily test \https/\svcb related behaviors. We detect 4 behavioral differences across all tested browsers.

\noindent \emph{Query Launch.}
Browsers supporting \svcb/\https records should launch \https DNS queries in the HEv3 defined order: \https, \aaaa, \arec; the latter two following the preference of address family. We captured the DNS query PCAPs launched during the testing phase and inspected the query order. All browsers launch DNS \https queries; however, Firefox is the only one that requires additional DoH~\cite{rfc8484} for performing DNS \https queries and subsequent operations, only on macOS (IC). This is further confirmed by Firefox version 129.0 release notes \cite{firefox129}. 
Furthermore, Firefox is the only one not following the predefined query order specified in HEv3 (IC).

HEv3 draft and RFC 9460 specify that
browsers may use the IP hints in the absence of the
authoritative records; however, there is no clearly specified
behavior in the case of negative answers (e.g., NXDOMAIN)
for \arec/\aaaa records. 
We further examine IP hint utilization when \arec/\aaaa queries return negative responses, a case not considered in prior work~\cite{Dong_2024}.
Chromium and Firefox exhibit hard failures when negative answers are returned for \arec/\aaaa,
whereas WebKit falls back to IP hints, leading to inconsistent
behaviors (UF).

\noindent \emph{Resolution Delay.} DNS queries should be launched asynchronously so that browsers do not require all responses to arrive before establishing a connection. However, browsers SHOULD wait a fixed period---namely, the resolution delay (RD)---before receiving their preferred address family (as previously defined in HEv2). 
HEv3 defines the same procedure for DNS \https record resolution, where the client may wait up to 50 ms for receiving the \https records before attempting any connection. 
%
First, we observe that none of the Chromium-based browsers or Firefox implement any resolution delay for \arec/\aaaa except for WebKit, which is consistent with findings in prior work regarding HEv2~\cite{Sattler_2025} although they primarily target Safari.
Our new experiments regarding HEv3 further reveal that the lack of resolution delay holds true for \svcb/\https records for all browsers, where the 50 ms resolution delay is not implemented by any (IC). Browser behaviors regarding \https resolution delay in iOS mobile testing remained inconsistent as the wait time for records varied across tests without conveying any precise value.
Only, Firefox on macOS shows the opposite non-compliant behavior: if the \https query receives no response, it does not fall back to available \arec/\aaaa records after the RD period, causing the connection to time out. This behavior blocks the fallback mechanism, restricting client's access to the service.




\subsection{Behavioral Analysis for Invalid RRs}
\label{subsec:invalid_analysis}

RFC 9460 defines exact requirements for malformed or self-inconsistent \smode records. An RRset may contain malformed \smode records, such as duplicated, misordered, or incorrectly formatted parameters. In such cases, the entire RRset MUST be rejected. For self-inconsistent records RFC 9460 defines that browsers MUST reject the particular record. 
We detect \emph{RFC non-compliant} behaviors in all 3 engines and report the issues to respective vendors.

\mypara{Self-Inconsistent Records with \noalpn.}
We find that both Firefox and WebKit do not reject self-inconsistent \smode records (RV) for the following type of zone structure.
\begin{tcolorbox}[dnsbox]
a.com. IN AAAA 2600::2092

a.com. IN HTTPS 1 . no-default-alpn port=44301
\end{tcolorbox}
RFC~9460 requires a record containing \noalpn to advertise \alpn; otherwise, the record is not self-consistent and MUST be rejected. However, both browser platforms accept this record and utilize the mentioned port parameter.

\mypara{Self-Inconsistent Records with \texttt{mandatory} key.}
RFC 9460 mentions that a record MUST have all \svcParams listed in mandatory key for self consistency. Otherwise the records become self-inconsistent and clients MUST reject such records. For example
\begin{tcolorbox}[dnsbox]
a.com. IN AAAA 2600::2092

a.com. IN HTTPS 1 . mandatory=alpn ech="..."
\end{tcolorbox}
For the given record client should not use ech and reject the record. However, none of the browsers implement this behavior and accept this type of records (RV). We cross checked this behavior with RFC authors and they assured that clients MUST reject them.

\noindent \emph{Vendor Disclosure:} We independently report the \noalpn  issue involving RFC violation to both Mozilla and Apple. Both reports have been acknowledged. Mozilla has already confirmed the findings while it is currently under investigation for security assessment at Apple. For the missing mandatory key issue involving RFC violation, we have also submitted 3 independent reports to respective browsers. 

\mypara{Malformed Records.} Our tests further reveal that WebKit fails to reject RRset with malformed \smode records (RV). RFC~9460 requires SvcParamKeys to appear in strictly increasing numeric order in the wire format; consequently, duplicate or misordered SvcParamKeys make a record malformed, requiring clients to reject the entire RRset. However, WebKit accepts both records with duplicate or misordered \svcParams. For example, for the following malformed record, WebKit utilizes the advertised \port parameter to establish the connection, while Chromium and Firefox correctly reject these malformed RRsets.

\begin{tcolorbox}[dnsbox]
a.com. IN AAAA 2600::2092

a.com. IN HTTPS 1 . port=44301 port=44301
\end{tcolorbox}

\noindent \emph{Vendor Disclosure:} We reported WebKit's acceptance of malformed \smode records to Apple. Apple acknowledged the report and it is currently under investigation for security assessment.

\subsection{Supplementary Analysis}

\mypara{Code corroboration.} To ensure correctness of our findings, 
we perform code corroboration for Chromium and Firefox which are open-sourced. The results validate our findings. Details on code corroboration are in Appendix~\ref{sec:code_cor}.

\mypara{Ablation study.} We perform an ablation study to evaluate the minimization technique for cross-record parameter combinations. 
We take an RRset of two records. For the to-be-selected record, we take 3 fixed record structures; for the remaining record, we take a combination of multiple \svcParams to inspect their impact on the to-be-selected record. In total, we run 270 test cases across 3 engines, and none of the cases provide any additional new behavioral divergence. Further details are in Appendix~\ref{appendix:ablation}.


\mypara{Server-side analysis.} To shed light on the impact of client-side behaviors for real-world server configurations, we perform analysis of DNS HTTPS records collected from Tranco top million websites by leveraging a public dataset~\cite{keyinfra_datasets}.
We identify real-world DNS records that may trigger problematic and diverging client-side behaviors, such as records involving \noalpn and \port parameters. 
The server-side analysis further complements the increasing importance of client-side behaviors. 
Further details are in Appendix~\ref{real_analysis}.

\section{Impact \& Discussion}

\textbf{Implications of our findings.}
The most common implication is the inconsistency in connection outcomes when using different browsers to connect to the same site. 
Some inconsistencies are oblivious to end users (e.g., using different \alpn), while consequences resulting in connection failure are more obvious and may cause confusion, as evident in browser bug reports. 
In addition, some inconsistencies imply different levels of security or privacy protection in the connection, e.g., connecting with v.s. without ECH. 
Last but not least, some non-compliant behaviors can be potentially leveraged by attackers to interfere with the connection establishment.

\mypara{Observed pattern of browser implementation choices.}
Overall, we observe that WebKit tends to utilize parameters from \svcb records whenever possible (except for lack of support with ECH), and in some cases, such aggressive utilization may actually violate RFC rules. 
On the contrary, we observe that Chromium-based browsers are the most conservative in leveraging service parameters, and choose to fall back to non-SVCB or even completely hard fail the connection.


\mypara{Working with stakeholders in the ecosystem.}
There exists an apparent gap between specified behaviors in RFC and actual implemented behaviors in browsers. Aside from behaviors that clearly diverge from RFC specifications, some behaviors are (intentionally) unspecified and left to the implementations. This results in divergent behaviors, the consequences of which may remain unclear until being explicitly tested. 
During our study, we have reached out to both RFC authors and browser teams for clarification due to ambiguities and under-specifications. 
One takeaway lesson we have learned is the importance of interaction between protocol designers and implementers, where implementers need to understand the unwritten implications of the protocol while the designers should take into consideration the needs from applications for the specifications. 

\mypara{Threats to Validity.}
Our test coverage is bounded by the behaviors represented in our RFC guided models. We manually validate the models against the extracted RFC requirements and cross-check the corresponding states and transitions. 
Our model enumerates record combinations within its scope, but exponential test-space growth makes exhaustive testing impractical. We apply RFC-guided minimization to preserve modeled behaviors and edge cases.
For \amode, we test chain lengths of 1 and 2, and packet traces confirm that no browser follows beyond depth 1, including WebKit, the only tested engine to follow \amode targets, supporting our bound without deeper exploration.
The testing results are subject to specific versions provided in Appendix~\ref{app:versions} and future versions may yield different results. However, the framework remains effective for future versions as well. 

\mypara{Ethics.}
Our study does not have any ethical concerns. We perform
modeling using publicly available RFC documents. We perform all tests using browsers locally installed in our operating
systems. We set up and use our own DNS resolvers and our
own domain name with our own authoritative DNS servers. We have disclosed the issues to appropriate vendors and include them with appropriate coordination.

\section{Conclusion}
We present DREAM, the first model-guided testing framework for client-side DNS resource record handling. 
Across five browsers in five operating systems, DREAM reveals 20
diverging behaviors. 
As DNS protocols continue to evolve, 
our framework provides a systematic foundation for evaluating DNS client-side conformance and uncovering inconsistencies that impact interoperability, reliability, and security.





\bibliographystyle{plain}
\bibliography{ref}

\appendix
\section{Code corroboration}
\label{sec:code_cor}
To solidify our findings, we inspect the two open source code bases of Chromium and Mozilla Firefox. The corresponding code base proves the correctness of our findings. In the following we describe some of the cases.

\subsection{Chromium Unsupported features:}
\label{subsubsec:port}
Our results indicate that Chromium-based browsers do not support certain \svcParams. Inspecting Chromium codebase, we identify that when any record utilizes port, Chromium adopts a continue statement to ignore the processing of that particular record and moves to the next one. Figure \ref{fig:port-filtering} provides the Chromium code snippet along with provided comments.

\begin{figure}[t]
\centering
\footnotesize
\begin{tcolorbox}[colback=gray!5,colframe=black,boxrule=0.5pt,
                  arc=2pt, left=4pt, right=4pt, top=4pt, bottom=4pt]
\begin{Verbatim}[fontsize=\footnotesize]
// Ignore services at a different port from the request 
// port. Chrome does not yet support endpoints diverging 
// by port.  Note that before supporting port redirects, 
// Chrome must ensure redirects to the "bad port list" 
// are disallowed. Unclear if such logic would belong  
// here or in socket connection logic.
if (service->port().has_value() &&
    service->port().value() != request_port) {
  continue;
}
\end{Verbatim}
\end{tcolorbox}
\caption{Chromium ignores HTTPS/SVCB service endpoints whose port differs from the request port.}
\label{fig:port-filtering}
\end{figure}

Similarly, for records with non-root \TargetName we see that Chromium skips them due not supporting follow up queries. The code also specifies the preference of \amode records over service mode records in all conditions. And further mentions that \amode is not supported. 

\subsection{Implementation Difference:}
We inspect optional behaviors like discarding RRset for not containing a record without \noalpn in Chromium-based browsers. However, we analyzed that Firefox utilize such RRsets. Code based analysis for both platforms ensure this divergence in behavior. In Chromium codebase, once the processing is done before moving on to the connection phase Chromium specifically checks if all records contain \noalpn, if so it clears all associated metadata for the entire RRset. Figure \ref{fig:noalpn} provides the exact code snippet utilized by Chromium for such cases.

\begin{figure}[t]
\centering
\footnotesize
\begin{tcolorbox}[colback=gray!5,colframe=black,boxrule=0.5pt,
                  arc=2pt, left=4pt, right=4pt, top=4pt, bottom=4pt]
\begin{Verbatim}[fontsize=\footnotesize]
// Ignore all records if they all mark "no-default-alpn". 
// Domains should always provide at least one endpoint 
// allowing default ALPN to ensure a
// reasonable expectation of connection success.
// draft-ietf-dnsop-svcb-https-12#section-7.1.2
if (!default_alpn_found) {
    metadatas.clear();
}
\end{Verbatim}
\end{tcolorbox}
\caption{Chromium ignoring all records if no record without \noalpn is available.}
\label{fig:noalpn}
\end{figure}

For this same behavior, we observe Firefox taking a different approach. Firefox processes the records one after another and attempts to select a record with a usable explicitly advertised \alpn. If all records contain \noalpn, they are not immediately discarded; instead, Firefox considers their explicitly advertised \alpn values, without allowing the default ALPN fallback. If no usable record is selected, Firefox abandons the HTTPS RRset and falls back to \arec/\aaaa resolution. 

This analysis helps us prove the correctness of our analyzed behavior and effectiveness of our system. For, WebKit related findings code corroboration is not feasible 
as the relevant processing logic resides in Apple's closed-source networking stack.


\section{Ablation Study}
\label{appendix:ablation}
For each engine, we fix the to-be-selected (priority-1) record to one of three representative anchor configurations, chosen to exercise the engine's documented RFC-permitted selection behavior (e.g., Firefox's prioritization of \texttt{ech}-bearing records), and fully cross the listed parameters in table~\ref{tab:ablation} on the non-selected (priority-2) record. We define a deviation as any case where the observed endpoint, port, ALPN, or ECH usage differs from the expected behavior for that anchor based on the engine's documented RFC selection rules (Table~\ref{tab:results-summary-converted}).
We observe zero deviations across all 270 cases, consistent with our RFC based analysis. Excluded dimensions (port and/or TargetName for Chromium and Firefox; ech for WebKit) are unsupported or unconditionally rejected by that engine regardless of value.
\begin{table*}[t]
\centering
\begin{tabular}{@{}llccc c@{}}
\toprule
\textbf{Engine} & \textbf{OS} & \textbf{Anchors} & \textbf{Dimensions Varied (Non-selected Record)} & \textbf{Cases} & \textbf{Deviations} \\
\midrule
Chromium & macOS & 3 & ipv4hint (3) $\times$ ipv6hint (3) $\times$ ech (2) & 54  & 0/54 \\
Firefox  & macOS & 3 & ipv4hint (3) $\times$ ipv6hint (3) $\times$ ech (2) $\times$ port (2) & 108 & 0/108 \\
WebKit   & macOS   & 3 & ipv4hint (3) $\times$ ipv6hint (3) $\times$ port (2) $\times$ TargetName (2) & 108 & 0/108 \\
\midrule
\multicolumn{4}{r}{\textbf{Total}} & \textbf{270} & \textbf{0/270} \\
\bottomrule
\end{tabular}
\caption{\smode multiple records \svcParams minimization ablation results. }
\label{tab:ablation}
\end{table*}


\section{Real Deployment Analysis}
\label{real_analysis}
We collect the latest snapshot \https deployment data of June 2026 from~\cite{Dong_2024} and analyze them.  Table~\ref{tab:https_deployment} provides the overview scenario of the current deployment status of \https records for Tranco Top 1M domains.
\begin{table*}[!t]
\centering
\small
\setlength{\tabcolsep}{6pt}
\renewcommand{\arraystretch}{1.08}

\begin{tabular}{llrr}
\toprule
\textbf{Category} & \textbf{Metric} & \textbf{Apex} & \textbf{\texttt{www}} \\
\midrule

Dataset
    & Total domains
    & 313,465
    & 439,679 \\

    & Domains with HTTPS records
    & 280,112 (89.36\%)
    & 311,772 (70.91\%) \\

    & Total HTTPS records
    & 280,278
    & 311,934 \\

\midrule

HTTPS RRset signing
    & With HTTPS-covering RRSIG
    & 24,050 (8.59\%)
    & 34,304 (11.00\%) \\

    & Without HTTPS-covering RRSIG
    & 256,062 (91.41\%)
    & 277,468 (89.00\%) \\

\midrule

AliasMode / ServiceMode
    & Domains with AliasMode
    & 108 (0.04\%)
    & 28 (0.01\%) \\

    & Domains with ServiceMode
    & 280,004 (99.96\%)
    & 311,744 (99.99\%) \\


    & Domains with multiple HTTPS records
    & 166 (0.06\%)
    & 161 (0.05\%) \\

\midrule

AliasMode signing
    & With HTTPS-covering RRSIG
    & 29 (26.85\%)
    & 7 (25.00\%) \\

    & Without HTTPS-covering RRSIG
    & 79 (73.15\%)
    & 21 (75.00\%) \\

\midrule

AliasMode targets
    & Root target (\texttt{.})
    & 1 (0.93\%)
    & 0 (0.00\%) \\

    & Non-root target
    & 107 (99.07\%)
    & 28 (100.00\%) \\



    & Exactly one AliasMode record
    & 108 (100.00\%)
    & 28 (100.00\%) \\

\midrule

ServiceMode signing
    & With HTTPS-covering RRSIG
    & 24,021 (8.58\%)
    & 34,297 (11.00\%) \\

    & Without HTTPS-covering RRSIG
    & 255,983 (91.42\%)
    & 277,447 (89.00\%) \\

\midrule

ServiceMode targets
    & Root target (\texttt{.})
    & 279,946 (99.98\%)
    & 311,709 (99.99\%) \\

    & Non-root target
    & 205 (0.07\%)
    & 179 (0.06\%) \\

    & Both root and non-root targets
    & 147 (0.05\%)
    & 144 (0.05\%) \\

\midrule

ServiceMode parameters
    & Contains \texttt{port}
    & 30 (0.01\%)
    & 18 (0.01\%) \\

    & More than one ServiceMode record
    & 166 (0.06\%)
    & 161 (0.05\%) \\

    & \texttt{no-default-alpn} in all ServiceMode records
    & 2 ($<$0.01\%)
    & 2 ($<$0.01\%) \\









\bottomrule
\end{tabular}

\caption{Deployment characteristics of HTTPS/SVCB records for apex and
\texttt{www} domains in our June 2026 Tranco Top-1M measurement.
Percentages are computed over the corresponding category.
An HTTPS RRset is considered signed when an RRSIG covering the HTTPS
RRset is present.
}
\label{tab:https_deployment}

\end{table*}

\section{ECH Behaviors}
\label{sec:ech}

According to RFC 9849 section 6.2, if the client attempts to connect to a server and does not have an ECHConfig structure available for the server, it SHOULD send a GREASE. We test this feature by not advertising any \ech parameter to the browsers. Chrome, Edge, Brave, and Firefox all use GREASE ECH. 
%


In cases where the server provides valid \ech configurations as \texttt{retry\_configs} that contain a supported version, clients SHOULD retry the handshake with a new transport connection using the server-provided configurations. We test this by setting a valid \ech string in the \ech \svcParams which is not associated with the target server. 
The server sends the original configurations in such a case as \texttt{retry\_configs}. 
From the captured packets, we observe that browsers first attempt to establish a handshake using the advertised \ech configuration in the \https record. Once it receives a \texttt{ServerHello}, it again launches a \clienthello utilizing the server's \ech configuration and encrypts the client hello. Because each configuration has a different public name, this behavior can easily be detected through packet analysis. 
This suggests that the browsers indeed retry the new configs. For Chrome, constraints apply in such cases as well. If the constraints are not maintained, \ech GREASE is utilized during the first \clienthello. 

For cipher suites, we observe that browsers utilize the configuration when supported KDF and AEAD algorithms are specified. Given a supported version, a supported cipher suite, ECH is successfully negotiated when both the \texttt{public\_name} is valid and the KEM ID is supported. However, if public\_key is invalid, all browsers result in a hard failure with \texttt{SSL\_PROTOCOL\_ERROR}.
We also test the maximum name length, which is used only to compute padding and has no noticeable impact on parsing or ECH utilization.

RFC 9848 also mentions, \textit{"The 'ech' SvcParam alters the contents of the TLS ClientHello if it is present. Therefore, clients that support ECH MUST NOT issue any TLS ClientHello until after SVCB resolution has completed."}
However, none of the browsers maintain this delay.
We further confirm this by adding  delays to the \https response, and all browsers establish a connection once they receive the preferred family address. We further inspect the \https record validations with the \ech parameter, and Chromium and Firefox discard them if they are duplicated or misordered.


\begin{table}[t]
  \centering
  \resizebox{\columnwidth}{!}{%
  \begin{tabular}{lccccc}
    \toprule
    \textbf{Browser} & \textbf{macOS} & \textbf{Windows}
    & \textbf{Android} & \textbf{Ubuntu} & \textbf{iOS} \\
    \midrule
    Chrome  & 146.0 & 146.0 & 146.0 & 146.0 & 151.0 \\
    Brave   & 146.0 & 146.0 & 146.0 & 146.0 & 151.0 \\
    Edge    & 146.0 & 146.0 & 146.0 & 146.0 & 150.0 \\
    Firefox & 149.0 & 149.0 & 149.0 & 149.0 & 153.0 \\
    Safari  & 26.4  & --    & --    & --    & 26.6 \\
    \bottomrule
  \end{tabular}%
  }
  \vspace{0.5em}
  \caption{Browser versions used for testing across operating systems.}
  \label{tab:browser-versions}
\end{table}

\begin{figure}[t]
  \centering
  \footnotesize
\begin{Verbatim}[frame=single, framesep=6pt, numbers=left, numbersep=6pt]
  eq check-order-sequence((alpn-key = V) , SPS, N:Nat) = 
    if N < 1 then check-order-sequence(SPS, 1) 
    else false fi .
  eq check-order-sequence(
    (no-default-alpn-key = V) , SPS, N:Nat) = 
    if N < 2 then check-order-sequence(SPS, 2)
    else false fi .
  eq check-order-sequence((port-key = V) , SPS, N:Nat) = 
    if N < 3 then check-order-sequence(SPS, 3) 
    else false fi .
  eq check-order-sequence(
    (ipv4hint-key = V) , SPS, N:Nat) = 
    if N < 4 then check-order-sequence(SPS, 4) 
    else false fi .
  eq check-order-sequence(
    (ech-key = V) , SPS, N:Nat) = 
    if N < 5 then check-order-sequence(SPS, 5) 
    else false fi .
  eq check-order-sequence(
    (ipv6hint-key = V) , SPS, N:Nat) = 
    if N < 6 then check-order-sequence(SPS, 6) 
    else false fi .
  eq check-order-sequence((K2 = V) , SPS, N:Nat) = 
    check-order-sequence(SPS, N) [owise] .
\end{Verbatim}
  \caption{Maude auxiliary function to check if parameter order is maintained in service mode records.}
  \label{fig:check-param-order}
\end{figure}

\section{Executable Model}
\label{appendix:executable_model}
The goal of our \functionalmodel is to verify that our generated cases trigger expected behavior in a compliant client. Therefore, we utilize our symbolic model structure and replace symbolic transitions with auxiliary functions capable of operating with real values. The auxiliary functions help us to verify the encoded transitions between two states with real values.  We utilize the same state definition from the symbolic model to construct the functional model, but in this case, a list of real records is expected.
Record structures are defined abstractly in Maude. 

For example, once record validation begins, the client should check parameter order and duplication before moving to the next state. The ordering constraint enforces that, for all parameters within a record, the following precedence relation is maintained: $\text{alpn} \prec \text{no-default-alpn} \prec \text{port} \prec \text{ipv4hint} \prec \text{ech} \prec \text{ipv6hint}$. The entire record set is considered invalid if any individual record violates any part of the ordering, and the client will fall back to a non-SVCB connection.



The \functionalmodel ensures this order
with the set of auxiliary functions in Figure \ref{fig:check-param-order}. 
The process begins by examining the parameter list and checking for the \texttt{alpn} key. If present, it must appear first; thus, its relative position must be less than one. If this condition holds, the process advances to the next parameter. Otherwise, if \texttt{alpn} does not appear first, its relative position will exceed one when encountered, leading to a rejection. Similarly,  utilizing relative position, we ensure order conformance for other parameters as well.
Similarly, depending on the presence or absence of \texttt{alpn}, the \texttt{no-default-alpn} parameter may validly appear at positions zero or one, while consistency is verified separately. If the relative position of the \texttt{no-default-alpn} parameter is greater than or equal to two, it indicates that other parameters appeared earlier, violating the required ordering. 
In this manner, we encode the symbolic transition corresponding to an auxiliary function to ensure that the generated test cases explicitly cover the specific transition. 

\section{Tested Browser Versions}
\label{app:versions}
Table \ref{tab:browser-versions} provides an overview of the specific versions of the browsers we tested in each operating system. For Android a subset of the behaviors were tested in version 147 due to automatic system updates. 

\begin{table*}
\centering
\small
\setlength{\tabcolsep}{4pt}
\renewcommand{\arraystretch}{1.2}

\begin{tabular}{p{2.2cm} | p{4.6cm} | c | c | c | c}
\toprule
\textbf{Phase} & \textbf{Feature} & \textbf{RFC/Draft}& \textbf{Chromium} & \textbf{Firefox} & \textbf{WebKit} \\

\midrule
\multirow{6}{*}{\parbox{2.2cm}{\centering \textbf{Query Launch Stage}}}
& Launch HTTPS Query & HEv3 Draft \cite{ietf-happy-happyeyeballs-v3-02} & \yes & \dual{\partok}{\yes} & \yes \\
& Maintain DNS Query Order & HEv3 Draft \cite{ietf-happy-happyeyeballs-v3-02}  & \yes & \rej & \yes \\

& Keep Process Asynchronous & HEv3 Draft \cite{ietf-happy-happyeyeballs-v3-02} & \yes & \dual{\rej}{\yes} & \yes \\
& Maintain Resolution Delay & HEv3 Draft \cite{ietf-happy-happyeyeballs-v3-02} & \nope & \nope & \partok \\
& Handle Negative Answers & HEv3 Draft \cite{ietf-happy-happyeyeballs-v3-02} & \nope & \nope & \yes \\

& Follow HEv3 Selection Rules & HEv3 Draft \cite{ietf-happy-happyeyeballs-v3-02} & \nope & \nope & \nope \\
\midrule
\rowcolor{yellow!20}
\multirow{5}{*}{\parbox{2.2cm}{\centering \textbf{Alias Record Processing}}}
& Follow Target Name & RFC 9460 \cite{rfc9460} & \nope & \nope & \yes \\
& Maintain Chain Length Limit & RFC 9460 \cite{rfc9460} & \nope & \nope & \yes \\
& Random Alias Record Selection & RFC 9460 \cite{rfc9460} & \nope & \nope & \partok \\
& Fallback in Alias Failure & RFC 9460 \cite{rfc9460} & \nope & \nope & \yes \\
& Discard Root Target & RFC 9460 \cite{rfc9460}  & \nope & \nope & \yes \\
& Ignore AliasMode SvcParams & RFC 9460 \cite{rfc9460}  & \yes & \yes & \yes \\

\midrule

\multirow{3}{*}{\parbox{2.2cm}{\centering \textbf{Combined Record Processing}}}
& Filter Alias Records & RFC 9460 \cite{rfc9460} & \yes & \yes & \rej \\
& Fall back in Alias Failure & RFC 9460 \cite{rfc9460}  & \nope & \nope & \partok \\
& Ignore root Alias Records & RFC 9460 \cite{rfc9460} & \partok & \yes & \yes \\

\midrule

\rowcolor{green!20}
\multirow{10}{*}{\parbox{2.2cm}{\centering \textbf{Service Record Processing}}}
& HTTPS Upgrade & RFC 9460 \cite{rfc9460} & \yes & \yes & \yes \\
\rowcolor{yellow!20}
& Follow Target name non root & RFC 9460 \cite{rfc9460} & \nope & \nope & \yes \\
& Process Record with non root Target & RFC 9460 \cite{rfc9460} & \nope & \nope & \yes \\
& Additional Target name query & RFC 9460 \cite{rfc9460} & \nope & \yes & \yes \\
& Process Record with root Target & RFC 9460 \cite{rfc9460} & \yes & \yes & \yes \\
& Utilize ALPN multiple values & RFC 9460 \cite{rfc9460} & \yes & \yes & \yes \\
\rowcolor{yellow!20}
& Utilize ALPN Single Value & RFC 9460 \cite{rfc9460} & \yes & \yes & \yes \\
& Utilize No Default Alpn  & RFC 9460 \cite{rfc9460} & \partok & \yes & \yes \\
& Support Use of Default ALPN
      & RFC 9460 \cite{rfc9460}
      & \partok
      & \partok
      & \yes \\
\rowcolor{yellow!20}
& Connect to Port & \cite{rfc9460}+\cite{ietf-happy-happyeyeballs-v3-02} & \partok & \yes & \yes \\
& Follow IP Hints multiple value & \cite{rfc9460}+\cite{ietf-happy-happyeyeballs-v3-02} & \partok & \nope & \yes \\
\rowcolor{yellow!20}
& Follow IP Hints single value  & \cite{rfc9460}+\cite{ietf-happy-happyeyeballs-v3-02} & \nope & \nope & \yes \\
& Fallback in Service End Point Failure & RFC 9460 \cite{rfc9460} & \nope & \yes & \yes \\

\midrule

\multirow{4}{*}{\parbox{2.2cm}{\centering \textbf{Multiple Record Management}}}
& Process multiple records  & RFC 9460 \cite{rfc9460} & \yes & \yes & \yes \\
& Applying sort (different priority) & RFC 9460 \cite{rfc9460} & \yes & \yes & \yes \\
& Highest priority record selection & RFC 9460 \cite{rfc9460} & \yes & \partok & \yes \\
& Random selection (same priority) & RFC 9460 \cite{rfc9460} & \yes & \rej & \yes \\

\midrule
\rowcolor{yellow!20}
\multirow{1}{*}{\parbox{2.2cm}{\centering \textbf{ECH Support}}}
& Establish ECH Connection & \cite{rfc9460}+\cite{rfc9848}+\cite{rfc9849} & \partok & \yes & \nope \\

\midrule

\multirow{3}{*}{\parbox{2.2cm}{\centering \textbf{Service Record Invalid cases}}}

& Duplicate Params
      & RFC 9460 \cite{rfc9460}
      & \yes
      & \yes
      & \rej \\
& Misordered Params
      & RFC 9460 \cite{rfc9460}
      & \yes
      & \yes
      & \rej \\
& Inconsistent Records
      & RFC 9460 \cite{rfc9460}
      & \partok
      & \rej
      & \rej \\


\bottomrule
\end{tabular}

\caption{
Summary of DNS Client behavior testing.
Green lines represent similar experiments conducted in previous studies. Yellow lines resemble previous experiments but with significant changes in experiment scope, complexity, and coverage. For symbols, \protect\yes~= supported,
\protect\partok~= partial/conditional,
\protect\rej~= RFC guideline not maintained,
and \protect\nope~= unsupported/not implemented.
}
\label{tab:results-summary-converted}
\end{table*}

\begin{table*}[!t]
  \centering
  \setlength{\tabcolsep}{6pt}
  \begin{tabular}{p{2.6cm} | p{4.9cm} | c | c | c | c}
    \toprule
    \textbf{Category}
      & \textbf{Test Case}
      & \textbf{RFC}
      & \textbf{Chromium}
      & \textbf{Firefox}
      & \textbf{WebKit} \\
    \midrule

    \rowcolor{green!20} 
    \multirow{2}{*}{\textbf{ECH Utilization}}
    & ECH retry-configuration support 
      & RFC 9849 \cite{rfc9849}
      & \yes
      & \yes 
      & \nope \\
    & GREASE ECH support 
      & RFC 9849 \cite{rfc9849}
      & \yes
      & \yes 
      & \nope \\
    \midrule

    \multirow{6}{*}{\textbf{Config Variation}}
    & Unsupported Version
      & RFC 9849 \cite{rfc9849}
      & \yes
      & \yes
      & \nope \\
    & Invalid Public Name
      & RFC 9849 \cite{rfc9849}
      & \partok
      & \yes
      & \nope \\
    & Unsupported Cipher Suites
      & RFC 9849 \cite{rfc9849}
      & \yes
      & \yes
      & \nope \\
    & Unsupported KEM ID
      & RFC 9849 \cite{rfc9849}
      & \yes
      & \yes
      & \nope \\
    & Max Name Length not maintained
      & RFC 9849 \cite{rfc9849}
      & \yes
      & \yes
      & \nope \\
    & Invalid Public Key
      & RFC 9849 \cite{rfc9849}
      & \yes
      & \yes
      & \nope \\
    \midrule

    \multirow{2}{*}{\textbf{Cross Analysis}}
    & Inner \clienthello Construction
      & RFC 9848 \cite{rfc9848}
      & \yes
      & \yes
      & \nope \\
    & TLS wait for HTTPS resolution
      & RFC 9848 \cite{rfc9848}
      & \nope
      & \nope
      & \nope \\
    \bottomrule
  \end{tabular}
  \vspace{0.4em}
  \caption{
  ECH experimental cases with unsupported configurations and invalid cases.
  Green colored rows portray similar experiments with the prior study \cite{Dong_2024}.
  For symbols, \protect\yes~= supported,
\protect\partok~= partial/conditional,
\protect\rej~= RFC guideline not maintained,
and \protect\nope~= unsupported/not implemented.
  }
  \label{tab:results-summary-ech}
\end{table*}

\section{Tested DNS Client Behaviors}
\label{appendix:behavior_list}
In the following section, we briefly describe the precise behaviors summarized in Table~\ref{tab:results-summary-converted}. 
\subsection{Query Launch Stage}
If the client is SVCB-optional or SVCB-reliant, they should follow the given rules while launching DNS queries.

\textbf{Launch HTTPS Query:}
Browsers supporting \https/\svcb  records should launch \https DNS queries along with \arec and \aaaa records.

\textbf{Maintain DNS Query Order:}
Clients should follow HEv3 defined order \https, \aaaa, \arec, latter two following the preference of address family while initiating any DNS resolution.

\textbf{Keep Process Asynchronous:}
Browsers should handle DNS resolution asynchronously and not wait for all answers.

\textbf{Maintain Resolution Delay:}
Browsers SHOULD wait a fixed time to receive their preferred address family and \https resource records. This waiting period is called resolution delay (RD). HEv3 specifies that a browser may wait up to 50 ms to retrieve \https records.

\textbf{Handle Negative Answers:}
Negative answers are applicable for \arec and \aaaa records and correspond to cases with no valid records. In such cases, browsers MAY utilize \ipfh or \ipsh to establish a connection if available.

\textbf{Follow HEv3 Selection Rules:} HEv3 mentions that the client SHOULD start record processing once some positive answers have been received, and a positive or negative answer has been received for preferred address family, and \svcb/\https service information has been received (or has received a negative response), or some positive answers have been received, and resolution delay has passed. 

\subsection{\amode Records}
RFC 9460 defines specific regulations for browsers in handling \amode records.

\textbf{Follow Target Name:} 
If an \amode record contains a valid \TargetName, browsers SHOULD launch additional \https, \aaaa, and \arec queries for the \TargetName and follow those queries to establish a connection. 

\textbf{Random Alias Record Selection:}
If multiple \amode records are available, clients should randomly select one.

\textbf{Fallback in Alias Failure:}
In cases where alias chains result in addresses that cannot be connected, clients should fall back to a non-SVCB connection.

\textbf{Discard Root Target:}
Root alias records indicate that the service does not exist. Clients MAY ignore such warnings and fall back to a non-SVCB connection.

\textbf{Ignore \amode \svcParams:}
Use of \svcParams is undefined for \amode; clients MUST ignore any \svcParams that are present. 

\textbf{Maintain Alias Chain Length Limit:} Browsers MUST apply a chain length limit while following \amode target so that they do not get stuck in a loop. The minimum value for this case should be 1.
\subsection{Combined Record Set}
Clients can receive a resource record set combining both \amode and \smode records. This section mainly discusses behaviors in such case.

\textbf{Filter Alias Mode Record:} Clients MUST ignore any \smode records if valid \amode records are present.

\textbf{Ignore root Alias Records }
RFC 9460 section 12 states that clients SHOULD discard root (".") \amode records, as they can be used to block clients from accessing services.

\textbf{Fallback in Alias Failure}
In case of combined \amode and \smode record, browsers should also fall back to a non-SVCB connection in case of \amode failure ignoring \smode alternatives.

\subsection{\smode Processing}
We test the following behaviors regarding \smode record processing.

\textbf{HTTPS Record Utilization}
Browsers SHOULD upgrade to \https connections when \https records exist.

\textbf{Follow non root \TargetName:}
When an alternative endpoint with a valid target is present, it is expected that browsers will follow that \TargetName by hints or authoritative records.

\textbf{Process Record with non-root target:}
If a non-root \smode record has associated \svcParams, clients are expected to utilize those.

\textbf{Additional Target Name Query:} 
Browsers should launch \arec and \aaaa queries for \smode \TargetName if not locally available.

\textbf{Process record with root target:} \smode records with a root target indicate to the owner, and clients SHOULD utilize available \svcParams for an optimized and secure connection.

\textbf{Alpn Utilization:}
Clients SHOULD utilize Application layer protocol negotiation (\alpn) parameters if present.

\textbf{Utilize \noalpn:}
\noalpn forces the browsers to utilize the advertised \alpn if they are valid.

\textbf{Support Use of Default \alpn}
RFC imposes an optional behavior to accommodate the use of default \alpn as a fallback mechanism. If no records support the use of default \alpn, clients MAY reject the entire RRset.

\textbf{Connect to Port:} Browsers are expected to utilize the port parameter to establish a connection with the alternative endpoint. If not supported the associated record should be ignored.

\textbf{Follow Single IP Hints:}
If \ipfh or \ipsh are available, clients MAY use them.

\textbf{Follow Multiple IP Hints:}
If multiple \ipfh or multiple \ipsh hints are available, clients SHOULD treat them as random, imposing no specific order.

\textbf{Fallback in Service Endpoint Failure:}
In case of any \smode endpoint failures, clients should fall back to non-SVCB connections.

\subsection{Multiple Record Management:}
There can be multiple \smode records in a resource record set. Following are the behaviors for such case

\textbf{Applying Sort:}
All browsers need to apply ascending sorting order based on \svcPriority.

\textbf{Highest Priority Record Selection:}
Browsers SHOULD select the highest priority record, i.e., the lowest \svcPriority

\textbf{Random Selection (Same Priority):}
There can be multiple \https record with same \svcPriority in a RRset. When such cases apply browsers should apply a random shuffle.

\subsection{Service Mode Records Invalid Cases:}
We also consider invalid \smode behaviors that might impact a connection.

\textbf{Duplicate Params:}
No \svcParams should be duplicated. If duplicates exist clients MUST reject the RRset.

\textbf{Misordered Params:}
\svcParams must maintain strict increasing order, otherwise client MUST reject the RRset.

\textbf{Inconsistent Record:}
If a \https record is not self consistent, clients MUST reject the particular record and MAY reject the entire RRset.

\subsection{Tested ECH Configurations}

In the following sections we describe the row wise behaviors summarized in Table \ref{tab:results-summary-ech} 

\textbf{}{ECH Support:}
Clients SHOULD utilize \ech configurations if present.

\textbf{GREASE ECH:}
If the client attempts to connect to a server and does not have an ECHConfig structure available for the server, it SHOULD send a GREASE. 

\textbf{ECH retry-configuration support:}
Clients SHOULD retry the connection if server provides a new config value which offers an \ech supported version.

\textbf{Unsupported Version.}
Clients SHOULD NOT attempt any \ech configuration whose version is not supported.

\textbf{Invalid Public name:}
If any such records are encountered, clients should ignore them and utilize GREASE.

\textbf{Unsupported Cipher Suites:}
If none of the advertised cipher suites are supported, clients should utilize GREASE.

\textbf{Max Name Length not maintained:}
For such cases, client should utilize the ech configuration without any effect.

\textbf{Invalid Public Key:}
Client should result corresponding error regarding invalid public key.


\textbf{Inner \clienthello Construction:}
RFC 9848 \cite{rfc9848} specifies the structural properties of the inner client hello constructed for ech.

\textbf{TLS Wait for HTTPS Resolution:}
clients that support ECH MUST NOT issue any TLS ClientHello until after SVCB resolution has completed.

\end{document}